\documentclass[letterpaper,journal]{IEEEtran}
\usepackage[T1]{fontenc}
\usepackage[utf8]{inputenc}
\usepackage{amsmath,amsfonts,amssymb}
\usepackage{array,booktabs,tabularx}

\newlength{\tableheaderheight}
\newcommand{\tableheading}[2][\linewidth]{%
  \parbox[c][\tableheaderheight][c]{#1}{\centering\bfseries #2\par}}
\usepackage{microtype}
\AddToHook{env/table/begin}{\microtypesetup{activate=false}}
\AddToHook{env/table*/begin}{\microtypesetup{activate=false}}
\usepackage{textcomp}
\usepackage{stfloats}
\usepackage{xurl}
\usepackage{graphicx}
\usepackage{cite}
\usepackage[hidelinks]{hyperref}
\begin{document}
\bstctlcite{moremoe-style}

\title{MORE-MoE: Memory-Optimized Route Expansion for Collaborative MoE Inference at the Edge}

\author{Yuchen~Pan$^{*}$,~%
        Liujianfu~Wang$^{*}$,~%
        Yuyang~Du,~%
        and~Soung~Chang~Liew,~\IEEEmembership{Life Fellow,~IEEE}%
\thanks{$^{*}$Y. Pan and L. Wang contribute equally to this work.}%
\thanks{Y. Pan, L. Wang, Y. Du, and S. C. Liew are with the Department of Information Engineering, The Chinese University of Hong Kong (e-mail: \{py025, wl024, yuydu, soung\}@ie.cuhk.edu.hk). S. C. Liew is the corresponding author.}
%\thanks{The work was partially supported by the Shenzhen-Hong Kong-Macao technical program (Type C) under Grant No. SGDX20230821094359004.}
}
% \markboth{IEEE Internet of Things Journal}{MORE-MoE: Memory-Optimized Route Expansion for Collaborative MoE Inference at the Edge}
\maketitle
\begin{abstract}
Mixture-of-Experts (MoE) models are well suited to collaborative edge inference, where expert computation is distributed across devices. Predictive expert offloading can reduce expert-loading latency by anticipating expert activations and preloading the required experts, but its effectiveness depends on achieving accurate and timely predictions under constrained resources. In particular, approaches that employ an auxiliary shadow model face a trade-off between the predictor's memory footprint and prediction accuracy. We present MORE-MoE, which addresses this trade-off through two complementary mechanisms: Role-Aware Hybrid Quantization, which aggressively quantizes routed experts while retaining higher precision for route-sensitive components, and Candidate Widening, which uses additional lightweight workers to preload more candidate experts. To maintain timely predictions for modern hybrid linear-attention MoE models, MORE-MoE reduces alignment overhead on the shadow's critical path through asynchronous and cyclic state alignment and Nonblocking Invalidation. The surplus workers can also be reassigned to mitigate stragglers. We implement MORE-MoE using OD-MoE as the underlying framework and evaluate it on Qwen3.6-35B-A3B. MORE-MoE can run its shadow model on a single 24-GiB consumer-grade GPU while achieving 99.24\% average route-prediction recall and a 94.82\% top-8 containment rate. It delivers nearly twice the decode throughput of BF16 OD-MoE and nearly 80\% of the throughput of a fully resident BF16 deployment.
\end{abstract}


\section{Introduction}\label{sec:1}

\looseness=-1
Mixture-of-Experts (MoE) models have emerged as a promising architecture for collaborative large language model (LLM) inference at the edge \cite{Li2025MoE,Xue2024WDMoE,10.1145/3680207.3765696}, where multiple devices work together to complete an inference task. MoE models offer two key advantages for such deployments. First, MoE computation is naturally parallelizable: experts selected by the router can be executed independently on different devices, allowing multiple edge devices to contribute their computing resources simultaneously \cite{Xue2024WDMoE,li2023lina}. Second, MoE models employ sparse computation, meaning that only a small subset of experts is activated for each token rather than all experts in the model \cite{3586589.3586709}. This allows each participating device to load only the experts required for the current computation into GPU memory (instead of hosting the full model as in dense LLMs), significantly reducing per-device GPU memory requirements \cite{Eliseev2023Fast,edgemoe}. Together, these properties make MoE models particularly well suited to collaborative inference across resource-constrained edge devices.

A promising approach to efficiently realizing these architectural advantages is predictive expert offloading, which anticipates future expert activations and preloads the required experts to overlap expert loading with ongoing computation \cite{fate,Madan2026Speculating,wang2025odmoe}. Although existing approaches differ in how expert activations are predicted, their effectiveness depends on achieving accurate and timely predictions under constrained computational, memory, and I/O resources. These challenges are particularly important in collaborative edge inference, where available resources are distributed across devices with potentially heterogeneous capabilities \cite{Li2025MoE, Xue2024WDMoE}.\footnote{Expert offloading stores expert weights in CPU memory and transfers them to GPU memory as needed. Accurate predictions allow the required experts to be prefetched before execution, reducing stalls caused by on-demand expert loading.}

\looseness=-1
Among existing predictive expert-offloading approaches, OD-MoE~\cite{wang2025odmoe} is particularly relevant to collaborative edge inference because it combines shadow-model-based expert prediction with distributed expert execution. Its evaluation demonstrates the potential of this approach, reporting expert-activation prediction accuracy of up to 99.94\%. OD-MoE coordinates inference across multiple edge machines, with one serving as the main node, another as the shadow node, and the remaining devices as expert workers. The main node executes the model's non-expert components and dispatches selected expert computations to the workers. Each worker dynamically loads the required experts into GPU memory, executes them, and returns the results to the main node. Meanwhile, the shadow node runs a lightweight, quantized replica of the original model ahead of the main model. Because the shadow model runs faster while closely tracking the main model's expert-routing behavior, OD-MoE uses its routing decisions to predict which experts the main model will activate. Based on these predictions, workers preload the required experts before they are needed, overlapping expert loading with ongoing computation to better utilize CPU--GPU I/O bandwidth. Since each worker loads only the required experts, OD-MoE reduces per-worker GPU memory requirements to less than 1 GiB, enabling low-cost IoT devices that have received relatively little attention in prior studies to participate in collaborative inference.

Despite the advantages of shadow-model-based expert prediction, maintaining close agreement between the shadow and main models' expert-routing behavior can require substantial GPU memory. For example, the shadow model reported in OD-MoE requires two RTX 3090 GPUs even with NF4 quantization. Such a configuration is impractical in many edge settings, where a single machine cannot be assumed to have multiple high-end GPUs. In fact, many local AI systems are built around a single consumer-grade GPU \cite{PowerInfer, pmlr-v202-sheng23a}. For example, many commercially available humanoid robots rely on a single RTX 3090/4090/5090-class GPU to support local inference \cite{sentinel}, whereas the high-accuracy OD-MoE shadow configuration exceeds the capacity of a typical 24--32 GiB consumer-grade GPU.

A common approach to reducing this memory requirement is to quantize the shadow model more aggressively, yet this introduces a new issue: as quantization errors accumulate, the shadow model's execution trajectory diverges from that of the original model, resulting in less accurate expert predictions \cite{wang2025odmoe,park-etal-2026-boundary}. When the shadow model fails to predict a required expert, that expert must instead be loaded on demand, making CPU--GPU I/O a bottleneck again \cite{wang2025odmoe,Eliseev2023Fast}.

The above observations highlight a critical dilemma in shadow-model-based expert prediction: \emph{\textbf{a larger, higher-precision shadow provides more accurate predictions but requires substantial GPU memory, whereas a smaller, more heavily quantized shadow is easier to deploy but produces less reliable predictions.}}

\looseness=-1
We address this dilemma through two complementary approaches. First, we design an efficient quantization scheme tailored to the shadow model's primary role: accurately predicting expert activations. \emph{\textbf{This design is motivated by the observation that model components vary in their importance to expert-activation prediction accuracy.}} Specifically, we retain higher precision for the route-sensitive non-expert backbone, including the routing network, to keep the shadow model's expert-selection behavior closely aligned with that of the main model. In contrast, expert parameters, which account for most of the model's GPU memory footprint \cite{pregate} but play a less direct role in expert selection, are quantized more aggressively. We call this scheme \emph{\textbf{Role-Aware Hybrid Quantization}}, which allows us to significantly reduce the shadow model's GPU memory footprint with only a modest reduction in prediction accuracy.

\looseness=-1
Second, we propose \emph{\textbf{Candidate Widening}}, a scheme that leverages additional lightweight workers to improve prediction coverage. This scheme improves the system's tolerance to errors in the shadow model's expert-activation predictions and is motivated by the observation that \emph{\textbf{edge deployments often contain numerous lightweight devices with limited but useful computational resources.}} For example, a smart factory may have a humanoid robot working alongside numerous sensors, embedded controllers, industrial PCs, and other computing devices distributed across the factory floor \cite{CHEN2025107535}. To utilize this pool of lightweight devices, we allow the shadow model to predict more candidate experts than the main model actually activates. Specifically, while the main model selects \(k\) experts per layer, the shadow predicts the top-\(G\) candidate experts (\(G > k\)), each of which is preloaded onto a separate worker. Since hosting a single expert requires only a small amount of GPU memory, existing lightweight devices can serve as additional expert workers. This approach broadens prediction coverage without requiring additional high-memory GPUs for the shadow model.

Based on these two design principles, we propose \textbf{MORE-MoE} (\textbf{\underline{M}}emory-\textbf{\underline{O}}ptimized \textbf{\underline{R}}oute \textbf{\underline{E}}xpansion for Collaborative MoE Inference at the Edge), a collaborative edge inference framework that achieves accurate expert predictions with practical GPU memory requirements. Here, memory-optimized refers to reducing the shadow model's memory footprint through Role-Aware Hybrid Quantization, while route expansion refers to widening the predicted expert candidate set across additional workers. We use OD-MoE as a case study to demonstrate how these mechanisms can be integrated into an existing predictive inference framework. Although our implementation is based on OD-MoE, the proposed mechanisms address more general challenges arising in predictive expert offloading and distributed MoE execution.

\looseness=-1
We evaluate MORE-MoE on Qwen3.6-35B-A3B \cite{qwen3.6-35b-a3b}. In our implementation, MORE-MoE uses a hybrid-quantized shadow model (BF16 for the non-expert backbone and NF4 \cite{QLORA} for routed experts). Importantly, quantization is applied only to the shadow model, while the main model and expert workers retain BF16 precision, preserving the original model's output quality. For Candidate Widening, we introduce two additional workers beyond the eight required for authoritative routed-expert execution. By combining these two designs, MORE-MoE maintains high prediction accuracy while substantially reducing the shadow model's GPU memory requirements. Our experimental results show that MORE-MoE achieves 99.24\% average route-prediction recall and a 94.82\% top-8 containment rate while fitting its shadow model on a single 24-GiB consumer-grade GPU. In comparison, INT8 OD-MoE achieves 96.71\% recall using a 38.72-GiB shadow model. MORE-MoE also outperforms several existing expert-prediction approaches, including FATE \cite{fate}, YALIS \cite{Madan2026Speculating}, and AdapMoE \cite{adapmoe}, in both prediction coverage and decode throughput when their predictors are integrated into the same distributed inference framework.

\looseness=-1
A further challenge in shadow-model-based expert prediction is maintaining sufficient alignment between the shadow and main models without sacrificing prediction lead. Numerical differences between the two models can accumulate over successive decoding steps, motivating periodic alignment to limit prediction drift. However, performing alignment at token boundaries, as in OD-MoE, can stall the shadow at the start of each prediction round. As a result, early-layer predictions may arrive too late for effective preloading. This delay becomes more severe for modern MoE models with hybrid linear-attention architectures \cite{yang2025gated, qwen3.6-35b-a3b}, where recurrent and convolutional states increase the per-step synchronization volume from tens of KiB to approximately 60 MiB on Qwen3.6-35B-A3B. However, our experiments indicate that accurate expert prediction can be maintained with exact token alignment for committed steps but only loose state alignment: providing the correct token alone restores most of its prediction accuracy, while state alignment mainly corrects residual drift. MORE-MoE therefore reduces alignment overhead on the shadow's critical path by transferring states asynchronously, refreshing recurrent states cyclically, and allowing the shadow to proceed speculatively using its own token.

\looseness=-1
Another practical challenge in collaborative edge inference is heterogeneous worker performance. Participating devices may differ in processing speed or experience temporary slowdowns due to competing workloads. Since an MoE layer can complete only after all selected experts return their results, a single slow worker can stall the entire layer \cite{li2023lina}. MORE-MoE mitigates such stragglers by reusing the surplus workers introduced by Candidate Widening. It profiles worker speeds to assign less likely candidates to consistently slower workers. Further, when a normally fast worker slows down temporarily, surplus workers can execute the same expert redundantly, and the main node accepts whichever result arrives first. The surplus workers thus switch between widening prediction coverage and mitigating stragglers as runtime conditions change. Because these mechanisms rely only on measured service times, we evaluate them by emulating persistent and transient slowdowns on our testbed.

To facilitate reproducibility and further research, we have open-sourced MORE-MoE at \url{https://github.com/Lauchlan-Pan/MORE-MoE}.

\section{Related Work}\label{sec:2}

\looseness=-1
Large-scale language models are increasingly being considered for edge and IoT deployments \cite{zheng2025edgellm,Li2025MoE,CHEN2025107535}. This trend has motivated extensive research into reducing the resource requirements of local inference. One major line of work focuses on enabling complete models to run on a single device through model compression and memory-efficient execution. Techniques such as low-precision quantization \cite{lin2024awq}, pruning \cite{frantar2023sparsegpt}, and low-rank factorization \cite{wang2025svdllm} reduce the memory footprint of model weights, while CPU--GPU offloading and hierarchical memory management store model parameters outside GPU memory and transfer them to the GPU when needed \cite{pmlr-v202-sheng23a,Eliseev2023Fast,edgemoe}. These approaches have enabled larger models to run on commodity hardware \cite{PowerInfer}. However, they remain constrained by the memory, computation, and I/O resources available to an individual device. As model sizes continue to grow, aggressive compression can affect model output quality and reasoning behavior \cite{wang2025svdllm,liu2025quantizationreasoning}, while frequent CPU--GPU parameter transfers may introduce data-transfer overhead and slow inference \cite{Eliseev2023Fast,pmlr-v202-sheng23a}. These limitations have motivated an alternative approach that distributes LLM inference across multiple devices rather than requiring a single device to accommodate the entire workload.

\looseness=-1
Collaborative inference adopts this approach by allowing multiple devices to jointly execute a model and pool their computation, memory, and communication resources. Existing systems distribute model computation across multiple nodes through techniques such as layer-wise model partitioning \cite{zhang2025edgeshard}, pipeline parallelism \cite{ma2024hpipe}, and tensor parallelism \cite{ye2024galaxy}. MoE models are particularly well suited to this distributed setting because their sparse expert activation enables computation to be distributed at the expert level \cite{3586589.3586709}. Recent work has therefore explored collaborative MoE inference through expert placement \cite{wu2026dancemoe}, communication-aware scheduling \cite{Xue2024WDMoE,li2023lina}, and distributed expert execution \cite{10.1145/3680207.3765696}. Compared with single-device compression or offloading, these approaches emphasize efficiently pooling resources across devices rather than relying solely on reducing the resource requirements of an individual node.

\looseness=-1
Within this line of research, predictive expert offloading offers a promising approach to reducing expert-loading overhead and improving the utilization of distributed resources by anticipating future expert activations \cite{fate,Madan2026Speculating,adapmoe,song2024promoe,mu2026domoe}. This approach is particularly relevant to edge environments, where participating devices often have limited GPU memory \cite{edgemoe}. OD-MoE \cite{wang2025odmoe} is an example of a system that combines expert prediction with distributed expert execution. MORE-MoE advances this predictive collaborative inference paradigm, focusing on making it more practical for resource-constrained edge and IoT environments and better suited to hybrid linear-attention MoE architectures \cite{yang2025gated,qwen3.6-35b-a3b}. Unlike approaches that directly quantize model weights for inference \cite{lin2024awq,edgemoe}, MORE-MoE confines quantization to an auxiliary predictor, retaining BF16 precision for the actual inference process.

\section{System Design}\label{sec:3}

This section introduces the design of MORE-MoE. To present each mechanism alongside its motivation, we include concise component-level validation results in the corresponding subsections. Unless otherwise noted, the results in this section are based on Stanford Alpaca prompts \cite{alpaca}, following the same experimental settings as OD-MoE \cite{wang2025odmoe}. A comprehensive experimental evaluation, including end-to-end comparisons, system-level performance, and ablation studies, is presented in Section IV.

\subsection{Preliminaries: Predictive Collaborative Inference and Prediction Metrics}

\looseness=-1
MORE-MoE adopts a predictive collaborative inference architecture in which expert activations are predicted in advance to reduce on-demand expert-loading overhead. We use OD-MoE as the underlying implementation framework, with model execution distributed across a main node, a shadow node, and multiple expert workers. The main node executes non-expert components of the MoE model (such as attention layers and routing), while workers load selected experts into GPU memory, execute them, and return their outputs. To reduce the delay caused by loading experts on demand, OD-MoE introduces Scaled Emulative Prediction (SEP). SEP runs a fast, quantized replica of the main model on a separate shadow node, keeping it ahead of the main model during inference. Leveraging the shadow model's earlier routing decisions, SEP predicts which experts the main model is likely to require in upcoming layers. Workers then preload these predicted experts before they are needed, allowing CPU--GPU expert transfers to overlap with model computation and thereby reducing expert-loading overhead.

If SEP fails to predict a required expert, a worker must load that expert on demand. The effectiveness of predictive offloading therefore depends on how closely the shadow model's routing decisions track those of the main model. However, numerical differences between the shadow and main models can accumulate over successive tokens and gradually cause their internal states to diverge, eventually leading to different routing decisions. OD-MoE mitigates this drift by realigning the shadow's tokens and attention KV states with those of the main model at each token boundary.

\looseness=-1
Nevertheless, the effectiveness of shadow-model-based predictive collaborative inference hinges on three assumptions that are difficult to satisfy in practical edge deployments: (1) that the shadow node has sufficient GPU memory to host an accurate, memory-intensive shadow model; (2) that the shadow can be tightly realigned with the main model at every token with little overhead; and (3) that all workers operate at similar speeds. MORE-MoE relaxes these assumptions through complementary mechanisms designed to improve prediction coverage, ensure timely predictions, and enhance distributed resource utilization, as detailed in the following subsections.

Before presenting the design details of MORE-MoE, we define two metrics used throughout the paper to quantify prediction quality: \textbf{route-prediction recall} and \textbf{candidate containment rate}.

For each routing decision \(d\), let \(A_{d}\) denote the set of \(k\) experts selected by the main model's router and \(C_{d}\) denote the candidate set predicted by the shadow model. We define the per-decision route-prediction recall as
\begin{equation}
r_{d} = \frac{|A_{d} \cap C_{d}|}{k},
\label{eq:1}
\end{equation}
where \(| \bullet |\) is the cardinality of a set. This metric measures the fraction of experts selected by the main model that are covered by the predicted candidate set.

We further define the per-decision candidate containment indicator as
\begin{equation}
h_{d} = \mathbf{1}\left\lbrack A_{d} \subseteq C_{d} \right\rbrack,
\label{eq:2}
\end{equation}
which equals \textbf{1} if and only if the predicted candidate set contains all experts selected by the main model.

Over a set of routing decisions \(\mathcal{D}\) (e.g., all layer-level routing decisions across generated tokens), we define the average route-prediction recall and candidate containment rate as
\begin{align}
R &= \frac{1}{\lvert\mathcal{D}\rvert}\sum_{d \in \mathcal{D}}^{}{r_{d},}
\label{eq:3}\\
H &= \frac{1}{\lvert\mathcal{D}\rvert}\sum_{d \in \mathcal{D}}^{}h_{d}.
\label{eq:4}
\end{align}
Here, \(R\) measures the average fraction of selected experts covered by the predicted candidate sets, whereas \(H\) measures the fraction of routing decisions in which all selected experts are covered.

\looseness=-1
For Qwen3.6-35B-A3B, each MoE layer contains 256 routed experts, of which the router selects \(k = 8\) per token, and one shared expert that is always activated \cite{qwen3.6-35b-a3b}. Since the shared expert does not require routing prediction, we refer to the candidate containment rate over routed experts as the \emph{\textbf{top-8 containment rate}}. Unlike average route-prediction recall, which measures the degree of expert coverage, the top-8 containment rate captures how often all eight required experts are included in the predicted candidate set. This distinction is particularly important for distributed expert execution, where an MoE layer cannot complete until all selected expert computations have finished. Even if seven of the eight experts are correctly predicted, the missing expert may still need to be loaded on demand, potentially delaying completion of the entire layer.

\looseness=-1
Under MORE-MoE's Candidate Widening scheme, the predicted candidate set contains more than \(k\) experts, with each candidate assigned to a separate worker. Importantly, \(h_{d} = 1\) does not require \(C_{d} = A_{d}\): some candidate experts may be preloaded but never used by the main model, since \(C_{d}\backslash A_{d}\) can be nonempty. Nevertheless, provided that the predicted candidates are preloaded in time, \(h_{d} = 1\) ensures that no on-demand expert loading is needed due to missed predictions. Accordingly, \(H\) characterizes the fraction of routing decisions for which such on-demand loading can be avoided, despite the possibility of unnecessary preloading.

Unless otherwise noted, the reported route-prediction recall and top-8 containment rate throughout the paper refer to \(R\) and \(H\), respectively, computed over all evaluated routing decisions. Throughout the tables, \textit{Recall} and \textit{Containment} denote the average route-prediction recall \(R\) and top-8 containment rate \(H\), respectively, both expressed as percentages.

\subsection{Role-Aware Hybrid Quantization}

Conventional quantization techniques aim to reduce model memory requirements while preserving output quality. In MORE-MoE, however, the objective is different: since the shadow model serves solely as an expert-activation predictor, quantization is designed to preserve its route-prediction accuracy rather than its output quality. This distinction motivates a role-aware quantization strategy that allocates precision according to the role of each model component in expert routing.

Expert selection depends on both the router's weights and input representation. Quantizing the router can directly perturb the routing logits, while quantizing upstream backbone components, such as attention and normalization, can alter the input representation supplied to the router. Such perturbations may change the relative ordering of the routing logits, causing the shadow model to select a different set of experts from the main model. Retaining these components at higher precision therefore helps limit routing-logit perturbations and preserve expert-selection consistency.

In contrast, routed experts are executed only after the routing decision has been made. Quantizing their parameters does not directly affect the routing decision within the same layer but can affect subsequent routing decisions indirectly through their contribution to the propagated hidden representations. However, the accumulation of such errors across decoding steps can be mitigated through token and state alignment between the main and shadow models, as described in Section III-D. These properties motivate more aggressive quantization of routed experts than of the route-sensitive backbone components.

Based on these observations, MORE-MoE introduces \textbf{Role-Aware Hybrid Quantization}, which retains the non-expert backbone at higher precision while aggressively quantizing the routed-expert parameters. For MoE models with hybrid linear-attention architectures, persistent recurrent and convolutional states are also maintained at higher precision to limit numerical error propagation across decoding steps. Since routed experts account for most of the model's parameter storage, this precision allocation substantially reduces the shadow model's memory footprint while limiting the degradation in route-prediction accuracy.

To understand how routing-logit perturbations affect expert-selection consistency, let \(\mathbf{z}_{l}\) and \({\hat{\mathbf{z}}}_{l}\) denote the routing logits of the main and shadow models, respectively, at MoE layer \(l\). Since expert selection is determined by the relative ordering of the routing logits, we define the routing margin as
\begin{equation}
m_{l} = z_{l,(k)} - z_{l,(k + 1)},
\label{eq:5}
\end{equation}
where \(z_{l,(j)}\) denotes the \(j\)-th largest element of \(\mathbf{z}_{l}\) and \(k\) is the number of routed experts selected per layer. Let \(\epsilon_{l} = \parallel {\hat{\mathbf{z}}}_{l} - \mathbf{z}_{l} \parallel_{\infty}\) denote the maximum absolute routing-logit perturbation. A sufficient condition for preserving the authoritative expert set is
\begin{equation}
2\epsilon_{l} < m_{l}.
\label{eq:6}
\end{equation}
This condition follows from the fact that the logit of a selected expert may decrease by at most \(\epsilon_{l}\), while that of an unselected expert may increase by at most \(\epsilon_{l}\). Reducing routing-logit perturbations thus allows the shadow model to preserve the authoritative expert set even when the routing margin is relatively small.

\looseness=-1
Table I evaluates the impact of different shadow-model quantization strategies on GPU memory usage and route-prediction quality. Uniformly reducing precision, as in the Uniform Q8 and Uniform Q4 configurations, lowers the memory footprint but causes a marked degradation in route-prediction accuracy. For example, Uniform Q4 reduces the shadow model's memory footprint to 22.72 GiB, but its top-8 containment rate drops to 49.03\%. Retaining the route-sensitive backbone at higher precision substantially improves prediction quality at only a modest memory cost: compared with Uniform Q4, Role-Aware Q4 increases the memory footprint by only 0.77 GiB while improving average route-prediction recall from 91.04\% to 95.82\% and top-8 containment rate from 49.03\% to 69.72\%. For the remaining experiments, MORE-MoE adopts the Role-Aware Q4 configuration so that the shadow model fits on a single 24-GiB consumer-grade GPU.

\begin{table}[!t]
\caption{Shadow-Model GPU Memory Usage and Route-Prediction Quality Across Precision Configurations}
\label{tab:1}
\centering
\footnotesize
\setlength{\tabcolsep}{2pt}
\renewcommand{\arraystretch}{1.18}
\setlength{\tableheaderheight}{3\baselineskip}
\begin{tabularx}{\columnwidth}{@{}>{\hsize=1.377118644\hsize\linewidth=\hsize\centering\arraybackslash}X>{\hsize=1.016949153\hsize\linewidth=\hsize\centering\arraybackslash}X>{\hsize=0.741525424\hsize\linewidth=\hsize\centering\arraybackslash}X>{\hsize=0.868644068\hsize\linewidth=\hsize\centering\arraybackslash}X>{\hsize=0.995762712\hsize\linewidth=\hsize\centering\arraybackslash}X@{}}
\toprule
\tableheading{Configuration} & \tableheading{Expert /\\Backbone\\Precision} & \tableheading{GPU\\Memory\\(GiB)} & \tableheading{Recall\\(\%)} & \tableheading{Containment\\(\%)} \\
\midrule
\mbox{BF16 Baseline} & \mbox{BF16 / BF16} & 68.19 & 100.00 & 100.00 \\
\mbox{Uniform Q8} & \mbox{INT8 / INT8} & 38.04 & 96.40 & 76.77 \\
\mbox{Uniform Q4} & \mbox{NF4 / NF4} & 22.72 & 91.04 & 49.03 \\
\mbox{Role-Aware Q8} & \mbox{INT8 / BF16} & 39.09 & 96.95 & 78.53 \\
\mbox{Role-Aware Q4} & \mbox{NF4 / BF16} & 23.49 & 95.82 & 69.72 \\
\bottomrule
\end{tabularx}
\end{table}

\looseness=-1
Although Role-Aware Hybrid Quantization limits routing-logit perturbations, the routing margin in (5) is determined by the authoritative model's routing logits. When this margin is small, even modest perturbations may alter expert selection. As shown in Table I, the top-8 containment rate of 69.72\% indicates that the shadow still misses at least one required expert in approximately 30\% of routing decisions. Rather than further increasing the precision of the shadow model, MORE-MoE relaxes the requirement for exact top-\(k\) agreement by expanding the predicted candidate set through Candidate Widening, as described in the next subsection.

\subsection{Candidate Widening}

\looseness=-1
In predictive expert offloading, the predicted candidate set is used to determine which experts to preload rather than which experts to execute. Therefore, the predictor does not need to limit its predictions to exactly \(k\) experts. Instead, it can predict a candidate set larger than the set of experts ultimately selected by the main model. Even when the predictor's top-\(k\) prediction is imperfect, all experts selected by the authoritative router may still be contained within this larger candidate set. This approach is practical because individual experts in MoE models have relatively small GPU memory footprints. For example, in our implementation of Qwen3.6-35B-A3B, each worker maintains a single dynamic expert slot, with approximately 350 MiB of measured incremental GPU memory usage during inference. This allows additional candidates to be preloaded on available edge workers with modest GPU memory overhead.

\looseness=-1
Motivated by these observations, MORE-MoE introduces \textbf{Candidate Widening}, a speculative expert-preloading scheme that expands the predicted candidate set beyond the number of activated experts. Under Candidate Widening, the shadow model predicts the top-\(G\) candidate experts for each MoE layer, with each candidate assigned to a separate worker for preloading into its GPU memory. When \(G = k\), the workers preload the same number of candidates as the authoritative router selects; when \(G > k\), the additional \(G - k\) workers preload surplus candidates. This expansion applies only to expert preloading; the shadow model itself continues to execute its top-\(k\) routed experts at each layer.

\looseness=-1
To understand how Candidate Widening improves tolerance to routing-logit perturbations, we build upon the routing-margin analysis in Section III-B. Let \(S_{l}\) denote the authoritative top-\(k\) expert set and \({\hat{S}}_{l}^{(G)}\) denote the shadow model's predicted top-\(G\) candidate set at layer \(l\). Rather than requiring exact agreement, Candidate Widening aims to achieve complete containment, i.e., \(S_{l} \subseteq {\hat{S}}_{l}^{(G)}\). Accordingly, we generalize the routing margin in (5) as
\begin{equation}
m_{l}^{(k,G)} = z_{l,(k)} - z_{l,(G + 1)},
\label{eq:7}
\end{equation}
where \(k \leq G < N\) and \(N\) is the number of routed experts in each MoE layer. Following the same reasoning as in (6), a sufficient condition for complete containment is
\begin{equation}
2\epsilon_{l} < m_{l}^{(k,G)}.
\label{eq:8}
\end{equation}
Under this condition, no expert ranked outside the authoritative top-\(G\) set can outrank any of the \(k\) authoritative experts in the shadow model, thereby guaranteeing complete containment. Since the routing logits are sorted in descending order, the generalized routing margin in (7) is nondecreasing with respect to \(G\). Increasing the candidate width therefore relaxes the sufficient condition in (8), making complete containment possible under larger routing-logit perturbations.

\looseness=-1
The improved prediction coverage provided by Candidate Widening reduces the need for on-demand expert loading during inference. While the shadow model predicts \(G\) candidates for each MoE layer, the authoritative router still independently selects exactly \(k\) experts. Workers whose preloaded experts are selected can begin execution immediately, while any experts missing from the predicted candidate set are loaded on demand by available workers. Workers not assigned to authoritative experts perform no expert computation for that layer. Thus, Candidate Widening trades additional speculative preloading for fewer prediction misses without increasing the number of routed experts executed during authoritative inference.

\looseness=-1
Table II shows the effect of increasing the candidate width from \(G = 8\) to \(G = 10.\) Increasing \(G\) from 8 to 9 raises average route-prediction recall from 95.82\% to 98.39\% and top-8 containment rate from 69.72\% to 88.51\%. With just two surplus workers, each incurring approximately 350 MiB of incremental GPU memory usage in our testbed, the Role-Aware Q4 shadow with \(G = 10\) achieves higher prediction quality (99.24\% recall, 94.82\% containment) than the Uniform Q8 shadow at $G=8$ (96.40\%, 76.77\%) and approaches the BF16 baseline (Table I). In comparison, the Uniform Q8 shadow consumes approximately 38 GiB of GPU memory and thus requires at least two 24-GiB consumer-grade GPUs, while the BF16 shadow consumes approximately 68 GiB and requires at least three such GPUs.

\begin{table}[!t]
\caption{Effect of Candidate Widening on Route-Prediction Coverage}
\label{tab:2}
\centering
\footnotesize
\setlength{\tabcolsep}{4pt}
\renewcommand{\arraystretch}{1.18}
\setlength{\tableheaderheight}{2\baselineskip}
\begin{tabularx}{\columnwidth}{@{}>{\hsize=0.859649123\hsize\linewidth=\hsize\centering\arraybackslash}X>{\hsize=1.210526316\hsize\linewidth=\hsize\centering\arraybackslash}X>{\hsize=0.859649123\hsize\linewidth=\hsize\centering\arraybackslash}X>{\hsize=1.070175439\hsize\linewidth=\hsize\centering\arraybackslash}X@{}}
\toprule
\tableheading{Candidate\\Width $G$} & \tableheading{Surplus\\Candidates $G-k$} & \tableheading{Recall\\(\%)} & \tableheading{Containment\\(\%)} \\
\midrule
8 & 0 & 95.82 & 69.72 \\
9 & 1 & 98.39 & 88.51 \\
10 & 2 & 99.24 & 94.82 \\
\bottomrule
\end{tabularx}
\end{table}

These results demonstrate the complementary roles of Role-Aware Hybrid Quantization and Candidate Widening. While the former limits routing-logit perturbations under a constrained shadow-model memory budget, the latter increases the magnitude of perturbations that can be tolerated by expanding the predicted candidate set. By combining these two mechanisms, MORE-MoE achieves high route-prediction coverage using a compact shadow model and a small number of additional lightweight workers, avoiding the need for one or two additional full-size GPUs dedicated to the shadow model.

Unless otherwise specified, we use \(G = 10\) as the default configuration for MORE-MoE.

\subsection{Alignment Strategies}

Although Role-Aware Hybrid Quantization and Candidate Widening improve prediction coverage under a constrained shadow-model memory budget, the effectiveness of predictive expert preloading also depends on prediction timeliness. In particular, communication overhead associated with alignment between the main and shadow models can consume the prediction lead required to hide expert-loading latency. This issue becomes especially pronounced for modern MoE models with hybrid linear-attention architectures, where blocking token-boundary alignment can introduce substantial state-synchronization overhead.

MORE-MoE addresses this challenge along three dimensions: (1) when state synchronization takes place, (2) how much state is transferred at each decoding step, and (3) whether the shadow must wait for the authoritative token before starting its next decoding step.

\textbf{Asynchronous Alignment.} For conventional softmax-attention architectures, token-boundary alignment can incur relatively little communication overhead because their KV caches are \emph{\textbf{append-only}}: each decoding step appends only the entries for the new token, allowing the main node to transfer only these incremental entries to the shadow model. However, the growing KV cache makes long-context inference expensive, as both its memory footprint and the attention computation per token increase linearly with context length. To address this limitation, recent MoE models increasingly adopt hybrid linear-attention architectures, combining recurrent attention layers with conventional full-attention layers. For example, the Qwen3.5 and Qwen3.6 series combine Gated DeltaNet (GDN) layers with full-attention layers at a 3:1 ratio \cite{yang2025gated, qwen3.6-35b-a3b}.

\looseness=-1
Unlike the append-only KV cache, the persistent recurrent and convolutional states of GDN layers are updated at each decoding step. Under direct state synchronization, full state alignment therefore involves transferring the updated GDN states rather than merely incremental entries. Let \(\mathcal{L}_{A}\) and \(\mathcal{L}_{R}\) denote the sets of full-attention and recurrent attention layers, respectively. The total state-alignment payload per decoding step is given by
\begin{equation}
V_{full} = \underbrace{\sum_{l \in \mathcal{L}_{A}} v_l^{KV}}_{V_{KV}} + \underbrace{\sum_{l \in \mathcal{L}_{R}}\left(v_l^{rec}+v_l^{conv}\right)}_{V_{GDN}},
\label{eq:9}
\end{equation}
where \(v_{l}^{KV}\) denotes the size of the incremental KV entries, and \(v_{l}^{rec}\) and \(v_{l}^{conv}\) denote the sizes of the recurrent and convolutional states, respectively. In Qwen3.6-35B-A3B, which contains 30 GDN layers and 10 full-attention layers, incorporating GDN-state alignment increases the per-step synchronization volume from tens of KiB to approximately 60 MiB.

Under token-boundary alignment, the entire state transfer takes place after the main model completes its current decoding step. Given a main--shadow communication bandwidth of \(B\) bytes/s, the synchronization latency is lower-bounded by
\begin{equation}
T_{sync}^{TB} \geq \frac{V_{full}}{B}.
\label{eq:10}
\end{equation}
Even under ideal transmission conditions, transferring 60 MiB over a 10-GbE link takes approximately 50 ms, excluding memory-copying and communication protocol overheads. More importantly, this synchronization latency lies directly on the shadow model's critical path, delaying the start of its next prediction round. Such a delay can consume a substantial portion of the prediction lead gained through faster shadow-model execution, causing even accurate expert predictions to arrive too late for effective preloading.

MORE-MoE addresses this problem through \textbf{Asynchronous Alignment,} motivated by the observation that each layer's updated state becomes available as soon as the corresponding layer completes execution, without waiting for subsequent layers. MORE-MoE therefore initiates the transfer of each KV increment or GDN state as soon as it becomes available, allowing state communication to overlap with the execution of subsequent layers on the main model.

\looseness=-1
To characterize this overlap, let \(a_{l}\) denote the time at which the updated state of layer \(l\) becomes available and \(v_{l}\) denote its transfer volume. Under an idealized ordered transfer stream, the completion time \(f_{l}\) of each state transfer can be expressed recursively as
\begin{equation}
f_{l} = \max\left( a_{l},f_{l - 1} \right) + \frac{v_{l}}{B},
\label{eq:11}
\end{equation}
where times are measured relative to the beginning of the current main-model decoding step and \(f_{0} = 0\). Let \(T^{M}\) denote the completion time of that decoding step. The remaining state-transfer latency at the token boundary is then
\begin{equation}
T_{sync}^{async} = \max\left( 0,f_{L} - T^{M} \right),
\label{eq:12}
\end{equation}
where \(L\) is the number of decoder layers. Unlike token-boundary alignment, which exposes the entire state-transfer latency, asynchronous alignment leaves only the portion of state communication that cannot be overlapped with main-model computation at the token boundary. In particular, when \(f_{L} \leq T^{M}\), all state transfers are completed by the time the main model finishes its current decoding step, resulting in zero residual state-transfer latency at the token boundary.

Our experiments demonstrate the substantial performance benefit of moving away from blocking token-boundary alignment. Under the same full-state synchronization policy, replacing token-boundary alignment with asynchronous state transfers and speculative token execution improves decode throughput from 3.63 to 7.06 tokens/s, an increase of approximately 94.5\% (Table V). This improvement is achieved without reducing the amount of synchronized state data, highlighting the importance of removing blocking synchronization from the inference critical path.

\textbf{Cyclic State Alignment.} While Asynchronous Alignment overlaps state communication with main-model computation, it does not reduce the total synchronization volume. Frequent transfers of GDN states therefore continue to consume substantial communication and memory I/O bandwidth, potentially interfering with concurrent model execution. Moreover, reducing the synchronization volume facilitates the completion of state transfers within the main model's decoding step. MORE-MoE achieves this reduction by exploiting the observation that accurate route prediction does not require exact state alignment at every decoding step.

Specifically, MORE-MoE partitions the GDN layers into \(s\) groups and synchronizes them in a round-robin manner. At each decoding step, only the GDN states in the current group are transferred, while incremental KV entries continue to be synchronized at every step. Thus, each GDN layer is refreshed once every \(s\) decoding steps, reducing the average per-step synchronization volume to
\begin{equation}
{\overline{V}}_{cyclic}(s) = V_{KV} + \frac{V_{GDN}}{s}.
\label{eq:13}
\end{equation}
Full state alignment corresponds to \(s = 1\). Increasing \(s\) reduces GDN-state traffic at the cost of allowing the shadow model's internal states to evolve independently for longer periods between authoritative state refreshes. The cycle length can therefore be selected according to the available communication and I/O budget.

\looseness=-1
We evaluate alignment using six Stanford Alpaca prompts, each generating 512 tokens, to examine prediction quality over a longer decoding horizon. All configurations use the Role-Aware Q4 shadow model with \(G = 8\) to isolate the effects of alignment policies from Candidate Widening. Table III shows the effects of different alignment policies on prediction quality. Without any alignment, the shadow quickly diverges from the main model, resulting in an average route-prediction recall of 28.81\% and a top-8 containment rate of 2.70\%. Synchronizing all KV and GDN states without token alignment partially restores prediction quality (70.41\% recall and 43.65\% containment). In contrast, aligning the token alone achieves 96.49\% recall and 73.61\% containment, approaching the 96.96\% and 76.96\% obtained with full alignment. These results indicate that token alignment plays the primary role in maintaining prediction quality, while explicit state alignment mainly corrects residual drift accumulated in the shadow's internal states.

\begin{table*}[!t]
\caption{Effect of Token, KV, and GDN-State Alignment on Route-Prediction Quality}
\label{tab:3}
\centering
\footnotesize
\setlength{\tabcolsep}{4pt}
\renewcommand{\arraystretch}{1.18}
\setlength{\tableheaderheight}{1\baselineskip}
\begin{tabularx}{\textwidth}{@{}>{\hsize=1.150000000\hsize\linewidth=\hsize\centering\arraybackslash}X>{\hsize=0.850000000\hsize\linewidth=\hsize\centering\arraybackslash}X>{\hsize=0.850000000\hsize\linewidth=\hsize\centering\arraybackslash}X>{\hsize=1.050000000\hsize\linewidth=\hsize\centering\arraybackslash}X>{\hsize=1.200000000\hsize\linewidth=\hsize\centering\arraybackslash}X>{\hsize=0.900000000\hsize\linewidth=\hsize\centering\arraybackslash}X@{}}
\toprule
\tableheading{Alignment Policy} & \tableheading{Token Alignment} & \tableheading{KV Alignment} & \tableheading{GDN Alignment} & \tableheading{Recall (\%)} & \tableheading{Containment (\%)} \\
\midrule
No Alignment & None & None & None & 28.81 & 2.70 \\
No Token & None & Every step & All 30 / step & 70.41 & 43.65 \\
No KV & Every step & None & All 30 / step & 96.92 & 76.64 \\
No GDN & Every step & Every step & None & 96.59 & 74.27 \\
Token Only & Every step & None & None & 96.49 & 73.61 \\
Cyclic-30 & Every step & Every step & 1 / step & 96.74 & 75.33 \\
Cyclic-3 & Every step & Every step & 10 / step & 96.90 & 76.42 \\
Full Alignment & Every step & Every step & All 30 / step & 96.96 & 76.96 \\
\bottomrule
\end{tabularx}

\end{table*}

Once the authoritative token is synchronized at every decoding step, prediction quality becomes relatively insensitive to the frequency of GDN-state alignment. Compared with full alignment, Cyclic-3 achieves nearly identical prediction quality (96.90\% recall and 76.42\% containment) while reducing per-step synchronization traffic from approximately 60 MiB to 20 MiB. Even less frequent synchronization, such as Cyclic-30, or completely omitting GDN alignment during decoding results in only modest additional degradation over the 512-token evaluation.

In our deployment, Cyclic-3 reduces the synchronization volume sufficiently to allow state transfers to be completed within the main model's decoding step under normal operating conditions, whereas full alignment does not. Cyclic-3 thus satisfies the condition \(f_{L} \leq T^{M}\) for zero residual state-transfer latency at the token boundary. Given its near-full-alignment prediction quality and substantially lower synchronization overhead, we adopt Cyclic-3 GDN alignment, together with per-token KV alignment, as the default configuration for the remaining experiments unless otherwise specified.

\textbf{Speculative Token Alignment.} Although asynchronous and cyclic state alignment substantially reduce state-transfer delays, the need to wait for the authoritative token remains. The shadow typically finishes a decoding step before the main model, yet it cannot begin the next step until the authoritative token becomes available. Consequently, the shadow loses its accumulated prediction lead at each token boundary, limiting the effectiveness of preloading for early layers.

\looseness=-1
MORE-MoE eliminates this wait by allowing the shadow to proceed speculatively while preserving exact token alignment for committed steps. After generating its own output token, the shadow immediately uses it as a provisional input to begin the next decoding step. The shadow may advance by at most one complete decoding step, spanning 40 layers in Qwen3.6-35B-A3B. If the authoritative token has not arrived by the end of that step, the shadow waits rather than proceeding to another token. The resulting shadow states, route predictions, and preload requests are treated as speculative until the authoritative token becomes available.

\looseness=-1
When the authoritative token arrives, MORE-MoE validates the speculative step. If the two tokens match, the speculative states and predictions are committed directly. Otherwise, MORE-MoE invalidates the speculative step and its associated predictions and preload requests, restores the shadow states to the preceding committed step, and re-executes the affected step using the authoritative token. Importantly, this recovery does not block the main model, which continues decoding normally while the shadow re-executes the affected step using the authoritative token and works to regain its prediction lead. We refer to this mechanism as \textbf{Nonblocking Invalidation}. It avoids the token-boundary wait when speculation succeeds and performs recovery in the background when it fails. In both cases, every committed shadow step is computed using the authoritative token, so token alignment remains exact even though its verification is deferred.

To evaluate the timing benefit of speculative token execution with Nonblocking Invalidation, we compare it with a configuration in which the shadow waits for the authoritative token before beginning each decoding step. Both configurations use \(G = 8\) and asynchronous Cyclic-3 alignment. We define the \textbf{in-time prediction rate} as the fraction of routing decisions for which the predicted candidate set arrives at the workers before the corresponding execution request from the main node.

\looseness=-1
Table IV shows that Nonblocking Invalidation is particularly effective for the early layers of each decoding step. For layers 0--2, 99.28\% of predictions arrive in time with Nonblocking Invalidation, compared with only 25.39\% when the shadow waits for the authoritative token. Across layers 0--5, the corresponding rates are 99.44\% and 56.29\%. From layer 6 onward, the difference becomes negligible because the shadow executes faster than the main model and can regain its prediction lead before the main model reaches those layers. Importantly, speculative-token mismatches occur in only 4.09\% of speculative steps in our experiments. Thus, Nonblocking Invalidation avoids the token-boundary wait in most steps, while the infrequent mismatches trigger background recovery without blocking the main model.

\subsection{End-to-End MORE-MoE Execution}

Fig. 1 summarizes the end-to-end execution and data flow of MORE-MoE, illustrating how the mechanisms introduced above operate together.

\begin{table}[!t]
\caption{Effect of Speculative Token Execution with Nonblocking Invalidation on In-Time Prediction Rate}
\label{tab:4}
\centering
\footnotesize
\setlength{\tabcolsep}{2.5pt}
\renewcommand{\arraystretch}{1.18}
\setlength{\tableheaderheight}{2\baselineskip}
\begin{tabularx}{\columnwidth}{@{}>{\hsize=0.506329114\hsize\linewidth=\hsize\centering\arraybackslash}X>{\hsize=1.181434599\hsize\linewidth=\hsize\centering\arraybackslash}X>{\hsize=1.350210970\hsize\linewidth=\hsize\centering\arraybackslash}X>{\hsize=0.962025316\hsize\linewidth=\hsize\centering\arraybackslash}X@{}}
\toprule
\tableheading{Layer\\Range} & \tableheading{Nonblocking\\Invalidation (\%)} & \tableheading{Wait for\\Exact Token (\%)} & \tableheading{Improvement\\(pp)} \\
\midrule
0--2 & 99.28 & 25.39 & +73.89 \\
0--5 & 99.44 & 56.29 & +43.15 \\
6--39 & 99.64 & 99.44 & +0.20 \\
\bottomrule
\end{tabularx}
\end{table}

\begin{figure*}[!t]
\centering
\includegraphics[width=\textwidth]{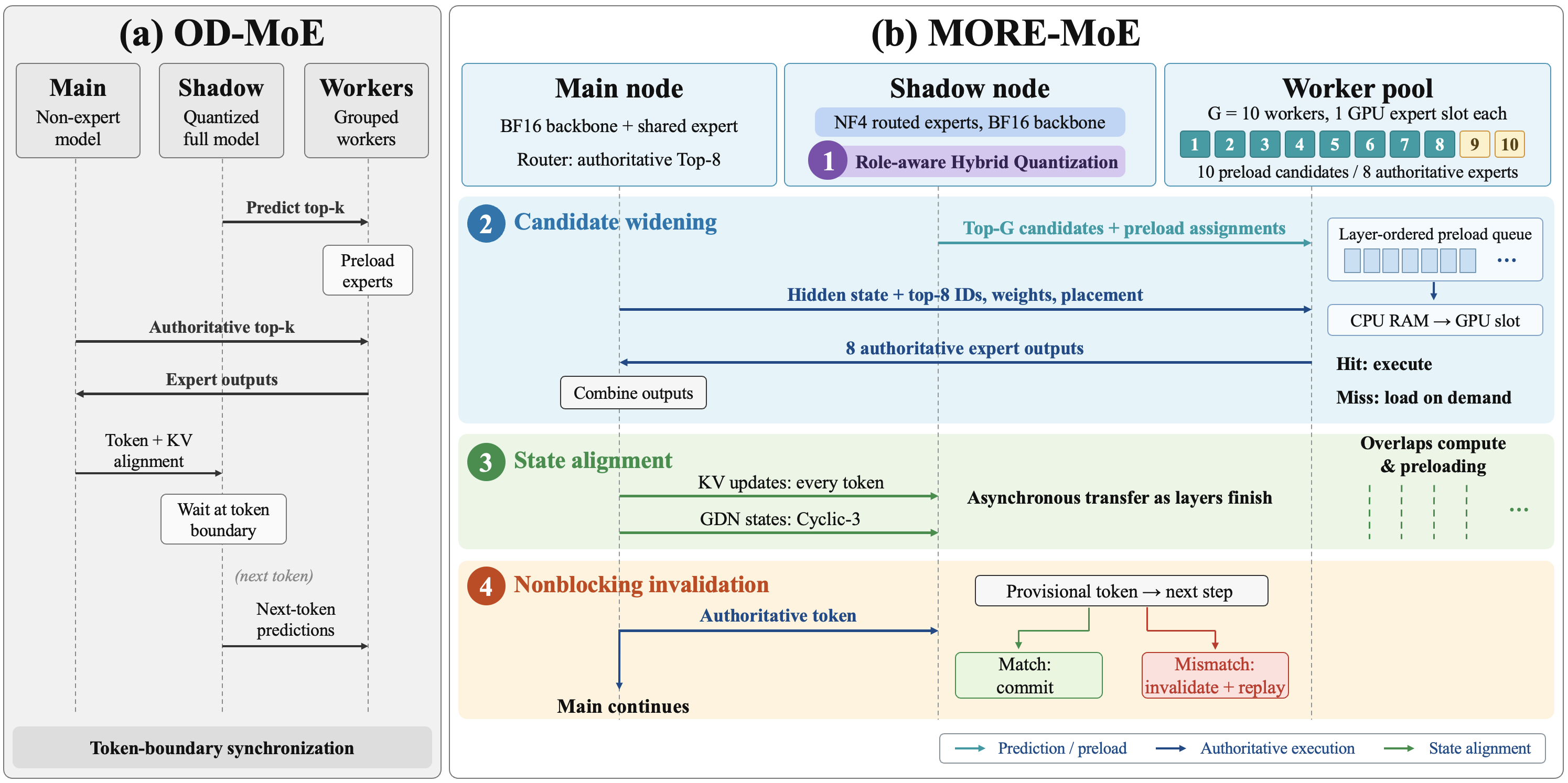}
\caption{End-to-end execution and data flow of (a) OD-MoE and (b) MORE-MoE.}
\label{fig:1}
\end{figure*}

\looseness=-1
During decoding, the hybrid-quantized shadow model runs ahead of the main model and produces route predictions for upcoming MoE layers. Using Candidate Widening, it selects the top-\(G\) candidate experts for each predicted layer and issues preload assignments, with each candidate assigned to one of the \(G\) active workers. Since the shadow can advance several layers ahead of the main model while each worker has only one dynamic GPU expert slot, a worker may receive multiple preload assignments before completing its current task. These assignments are queued and executed in order.

\looseness=-1
As the main model proceeds to a new MoE layer, its router selects the authoritative top-\(k\) experts. The main node multicasts a decoding request containing the hidden state, the selected expert IDs, their routing weights, and worker assignments. If a selected expert has already been preloaded onto a worker's GPU, execution begins immediately; otherwise, a worker loads the expert on demand before executing it. The workers return their expert computation outputs to the main node over persistent TCP connections. Meanwhile, the main node executes the shared expert locally while waiting for the workers' routed-expert results. Once these results arrive, the main node combines the outputs of the shared and routed experts before proceeding to the next layer. Throughout this process, the main node and expert workers execute the original model in BF16 precision. MORE-MoE therefore preserves the output quality of BF16 inference without introducing lossy quantization into the authoritative computation.

Meanwhile, state synchronization with the shadow proceeds concurrently with the main model's execution. The main node asynchronously transfers updated KV entries and selected GDN states to the shadow as they become available, overlapping state synchronization with the remaining computation of the current decoding step. Under the default Cyclic-3 alignment policy, all full-attention KV updates are synchronized at every step, while the 30 GDN layers are divided into three groups, with 10 GDN states refreshed per step.

\looseness=-1
Once the shadow finishes all layers of a decoding step, it produces a provisional output token and immediately uses it to begin the next step. When the main model completes the corresponding decoding step, it produces the authoritative output token and sends it to the shadow for validation. If the two tokens match, the speculative step and its route predictions are committed. If they differ, the speculative step and its associated predictions are invalidated, and the shadow re-executes the affected step using the authoritative token while the main model continues decoding. This process repeats across subsequent tokens, maintaining a pipelined execution in which route prediction and expert preloading remain ahead of authoritative computation whenever possible.

From a system perspective, MORE-MoE improves the effectiveness of predictive collaborative inference by addressing shadow-model memory requirements, prediction coverage, and prediction timeliness jointly. Role-Aware Hybrid Quantization enables accurate expert prediction under practical GPU memory constraints, while Candidate Widening reduces on-demand expert loading by improving prediction coverage. The three alignment mechanisms reduce main--shadow synchronization overhead and preserve the shadow model's prediction lead. Together, these mechanisms enable accurate and timely expert preloading without requiring a memory-intensive shadow model.

\section{Experiments}\label{sec:9}

Our experiments evaluate the effectiveness of the individual mechanisms proposed in MORE-MoE and their combined benefits for predictive collaborative MoE inference. We evaluate MORE-MoE on Qwen3.6-35B-A3B, a 35B-scale hybrid MoE model with 40 MoE layers and 256 routed experts per layer. The main node uses the Hugging Face Transformers framework \cite{wolf-etal-2020-transformers}, with the routed-expert execution mechanism modified to support distributed expert computation. The main model and expert workers use BF16 precision, while the shadow model adopts the Role-Aware Q4 configuration described in Section III by default.

\looseness=-1
Our distributed testbed consists of one main node, one shadow node, and up to ten expert workers. Both the main node and the shadow node are equipped with a single NVIDIA RTX 3090 GPU. Due to hardware availability, each expert worker also uses an RTX 3090 GPU, although its measured peak incremental GPU memory usage is approximately 350 MiB. The main and shadow nodes are connected through a direct 10-GbE link, while each expert worker uses a 2.5-GbE connection. Decoding requests and preload assignments are delivered via UDP IP multicast, while expert computation results are returned through persistent TCP connections.

We measure inference speed using decode throughput, defined as the number of tokens generated per second during autoregressive decoding. Our evaluation uses Stanford Alpaca prompts, following the benchmark methodology adopted by OD-MoE, with decoding configurations adapted to Qwen3.6-35B-A3B. Each evaluated configuration generates exactly 128 output tokens with a batch size of one and greedy decoding. Early termination is disabled to ensure that all configurations execute the same number of decoding steps. GPU memory usage is measured as the peak GPU memory consumption during inference, summed across all GPUs hosting the shadow model. The reported results are averaged across the evaluation runs. The table headings \textit{Throughput} and \textit{Shadow Memory} denote decode throughput and shadow-model GPU memory usage, respectively.

\looseness=-1
Table V summarizes the end-to-end performance of the baselines and MORE-MoE ablations. \textbf{Local BF16} keeps the complete BF16 model resident on a separate server equipped with eight RTX 3090 GPUs, serving as the fully resident baseline. \textbf{No Shadow} uses a main node and eight expert workers without a shadow model or predictive preloading mechanism; all required experts are therefore loaded on demand. \textbf{Uniform Q4} (\(G = 10\)) is identical to MORE-MoE (\(G = 10\)) except that it uses NF4 for both the routed experts and the non-expert backbone, following the Uniform Q4 configuration in Table I. \textbf{Asynchronous Full} is identical to MORE-MoE (\(G = 8\)) except that it synchronizes the states of all 30 GDN layers at every decoding step instead of using Cyclic-3 alignment. \textbf{Token-Boundary Full} uses the same full-state alignment policy but performs all state transfers at token boundaries rather than overlapping them with computation. This imposes a global synchronization barrier that prevents both the main and shadow models from proceeding to the next decoding step until alignment is complete. Under this policy, the shadow model does not perform speculative token execution. \textbf{Wait for Exact Token} is identical to MORE-MoE (\(G = 8\)) except that it disables Nonblocking Invalidation, requiring the shadow to wait for the authoritative token before beginning the next decoding step. The \textbf{MORE-MoE} configurations use the complete design described in Section III, including Role-Aware Q4, asynchronous Cyclic-3 alignment, and Nonblocking Invalidation, with Candidate Widening applied when \(G > 8\).

Compared with No Shadow, MORE-MoE with G=8 increases decode throughput from 4.45 to 7.45 tokens/s, representing an improvement of more than 67\% with the same number of expert workers and demonstrating the system-level benefit of MORE-MoE's predictive expert-loading design. With G=10, MORE-MoE further achieves 7.63 tokens/s, reaching approximately 80\% of the throughput of the fully resident Local BF16 deployment. Importantly, MORE-MoE achieves this performance without keeping the complete model resident on an eight-GPU server. Instead, its compact shadow model fits on a single 24-GiB consumer-grade GPU, while expert execution is distributed across workers with modest GPU memory requirements. These results show that MORE-MoE recovers a substantial fraction of fully resident inference performance while significantly reducing the centralized GPU resources required for predictive collaborative inference.

\begin{table}[!t]
\caption{End-to-End Performance of Baselines and MORE-MoE Ablations}
\label{tab:5}
\centering
\footnotesize
\setlength{\tabcolsep}{2pt}
\renewcommand{\arraystretch}{1.18}
\setlength{\tableheaderheight}{2\baselineskip}
\begin{tabularx}{\columnwidth}{@{}>{\hsize=1.652542373\hsize\linewidth=\hsize\centering\arraybackslash}X>{\hsize=0.656779661\hsize\linewidth=\hsize\centering\arraybackslash}X>{\hsize=0.720338983\hsize\linewidth=\hsize\centering\arraybackslash}X>{\hsize=0.974576271\hsize\linewidth=\hsize\centering\arraybackslash}X>{\hsize=0.995762712\hsize\linewidth=\hsize\centering\arraybackslash}X@{}}
\toprule
\tableheading{Configuration} & \tableheading{Active\\Workers} & \tableheading{Recall\\(\%)} & \tableheading{Containment\\(\%)} & \tableheading{Throughput\\(tokens/s)} \\
\midrule
\mbox{Local BF16} & -- & -- & -- & 9.74 \\
\mbox{No Shadow} & 8 & -- & -- & 4.45 \\
\addlinespace[2pt]
\mbox{Uniform Q4, \(G = 10\)} & 10 & 96.62 & 75.06 & 7.48 \\
\mbox{Token-Boundary Full} & 8 & 95.89 & 69.71 & 3.63 \\
\mbox{Asynchronous Full} & 8 & 95.96 & 69.47 & 7.06 \\
\mbox{Wait for Exact Token} & 8 & 95.84 & 69.70 & 7.30 \\
\addlinespace[2pt]
\mbox{MORE-MoE, \(G = 8\)} & 8 & 95.82 & 69.72 & 7.45 \\
\mbox{MORE-MoE, \(G = 9\)} & 9 & 98.39 & 88.51 & 7.57 \\
\mbox{MORE-MoE, \(G = 10\)} & 10 & 99.24 & 94.82 & 7.63 \\
\bottomrule
\end{tabularx}
\end{table}

The ablation results confirm the component-level findings of Section III at the end-to-end level. Replacing Role-Aware Hybrid Quantization with Uniform Q4 at \(G = 10\) reduces average route-prediction recall from 99.24\% to 96.62\% and the top-8 containment rate from 94.82\% to 75.06\%, resulting in a decrease in decode throughput from 7.63 to 7.48 tokens/s. These results demonstrate that Role-Aware Hybrid Quantization and Candidate Widening are complementary: adding two surplus candidates alone cannot fully compensate for the loss of prediction quality caused by uniform quantization.

\looseness=-1
Furthermore, replacing blocking token-boundary alignment with asynchronous state transfers and speculative token execution nearly doubles decode throughput from 3.63 to 7.06 tokens/s, while Cyclic-3 alignment further increases throughput to 7.45 tokens/s. Disabling Nonblocking Invalidation (Wait for Exact Token) reduces decode throughput from 7.45 to 7.30 tokens/s. Notably, route-prediction quality remains nearly unchanged across these alignment configurations, indicating that their performance improvements arise primarily from reduced synchronization overhead and improved prediction timeliness rather than increased prediction coverage. Candidate Widening improves performance through a complementary mechanism: increasing \(G\) from 8 to 10 raises decode throughput from 7.45 to 7.63 tokens/s by improving prediction coverage and reducing the frequency of on-demand expert loading.

The ablation results also provide insight into the relative importance of expert-loading and communication overhead. Increasing the candidate width from 8 to 10 substantially improves the top-8 containment rate by 25.10 percentage points yet increases decode throughput by only 2.42\%. This suggests that the expert-loading bottleneck has already been substantially alleviated in our system, with further performance improvements increasingly constrained by communication and computation overhead. This observation is consistent with the fine-grained expert architecture of Qwen3.6-35B-A3B, whose individual routed experts are substantially smaller than those of Mixtral-8x7B evaluated in OD-MoE. Specifically, the BF16 weights of an individual routed expert occupy approximately 6 MiB in Qwen3.6-35B-A3B, compared with 336 MiB in Mixtral-8x7B. While smaller experts reduce the cost of on-demand loading, hybrid linear-attention architectures substantially increase state-synchronization overhead under conventional token-boundary alignment. These architectural differences help explain why optimizing alignment yields considerably larger throughput improvements than further increasing prediction coverage in our evaluation.

\looseness=-1
To evaluate the effectiveness of MORE-MoE's shadow-based prediction approach relative to alternative expert-prediction methods, we consider three existing approaches: FATE \cite{fate}, YALIS \cite{Madan2026Speculating}, and AdapMoE \cite{adapmoe}. Since these methods do not natively support Qwen3.6-35B-A3B or our distributed inference setup, we integrate each baseline predictor into the MORE-MoE framework in place of the shadow-based predictor, following the designs described in their respective publications or released implementations. The rest of the distributed expert-offloading and authoritative execution pipeline remains unchanged across all methods. FATE predicts next-layer expert assignments by applying the router to the current-layer representation. YALIS estimates the next-layer representation using calibrated expert-output vectors and performs routing on this approximation. AdapMoE uses a prediction mechanism similar to FATE but incorporates adaptive gating. In our implementation, all three baseline predictors run synchronously on the main node, so their prediction overhead is included in the reported end-to-end throughput.

As shown in Table VI, the three baseline approaches achieve similar aggregate prediction quality, with average route-prediction recall of approximately 77--78\% and top-8 containment rates of about 14--15\%. However, similar aggregate results do not necessarily imply similar routing predictions. For example, the candidate sets predicted by FATE and YALIS differ in 48.6\% of routing decisions, despite their nearly identical aggregate prediction quality. FATE and AdapMoE also achieve comparable prediction quality, which is less surprising because both rely on similar adjacent-layer routing approximations, although AdapMoE additionally incorporates adaptive gating.

\begin{table}[!t]
\caption{Comparison with Existing Expert-Prediction Methods}
\label{tab:6}
\centering
\footnotesize
\setlength{\tabcolsep}{2pt}
\renewcommand{\arraystretch}{1.18}
\setlength{\tableheaderheight}{2\baselineskip}
\begin{tabularx}{\columnwidth}{@{}>{\hsize=1.652542373\hsize\linewidth=\hsize\centering\arraybackslash}X>{\hsize=0.656779661\hsize\linewidth=\hsize\centering\arraybackslash}X>{\hsize=0.720338983\hsize\linewidth=\hsize\centering\arraybackslash}X>{\hsize=0.974576271\hsize\linewidth=\hsize\centering\arraybackslash}X>{\hsize=0.995762712\hsize\linewidth=\hsize\centering\arraybackslash}X@{}}
\toprule
\tableheading{Configuration} & \tableheading{Active\\Workers} & \tableheading{Recall\\(\%)} & \tableheading{Containment\\(\%)} & \tableheading{Throughput\\(tokens/s)} \\
\midrule
\mbox{FATE} & 8 & 78.15 & 14.86 & 4.63 \\
\mbox{YALIS} & 8 & 78.41 & 15.10 & 4.51 \\
\mbox{AdapMoE} & 8 & 77.14 & 14.42 & 4.10 \\
\addlinespace[2pt]
\mbox{MORE-MoE, \(G=8\)} & 8 & 95.82 & 69.72 & 7.45 \\
\mbox{MORE-MoE, \(G=10\)} & 10 & 99.24 & 94.82 & 7.63 \\
\bottomrule
\end{tabularx}
\end{table}

\looseness=-1
With the same eight-worker configuration, MORE-MoE achieves 95.82\% average route-prediction recall and a 69.72\% top-8 containment rate, compared with approximately 78\% recall and 15\% containment for the baselines. Its decode throughput reaches 7.45 tokens/s, compared with 4.10--4.63 tokens/s for FATE, YALIS, and AdapMoE. With Candidate Widening at \(G = 10\), prediction quality further improves to 99.24\% recall and a 94.82\% top-8 containment rate, while throughput increases to 7.63 tokens/s. These gains arise from two complementary factors. First, MORE-MoE provides substantially higher prediction coverage, reducing the frequency of on-demand expert loading. Second, its dedicated compact shadow model runs ahead of the main model, allowing route prediction and expert preloading to overlap with authoritative inference. In contrast, the baseline predictors operate synchronously on the main node, so their prediction overhead is incurred during authoritative execution.

\looseness=-1
Finally, to evaluate the combined benefits of the proposed mechanisms within an existing predictive collaborative inference framework, we compare MORE-MoE with our implementation of OD-MoE on Qwen3.6-35B-A3B using the same workload and decoding settings.\footnote{The OD-MoE baselines follow the original implementation design, with additional GPUs allocated to the shadow model when its memory requirements exceed the capacity of a single RTX 3090.}
\begin{table}[!t]
\caption{Comparison with OD-MoE Under Different Shadow-Model Precision Configurations}
\label{tab:7}
\centering
\footnotesize
\setlength{\tabcolsep}{0.75pt}
\renewcommand{\arraystretch}{1.18}
\setlength{\tableheaderheight}{3\baselineskip}
\begin{tabularx}{\columnwidth}{@{}>{\hsize=1.814068285\hsize\linewidth=\hsize\centering\arraybackslash}X>{\hsize=0.735499794\hsize\linewidth=\hsize\centering\arraybackslash}X>{\hsize=0.567667626\hsize\linewidth=\hsize\centering\arraybackslash}X>{\hsize=1.115590292\hsize\linewidth=\hsize\centering\arraybackslash}X>{\hsize=1.036610448\hsize\linewidth=\hsize\centering\arraybackslash}X>{\hsize=0.730563554\hsize\linewidth=\hsize\centering\arraybackslash}X@{}}
\toprule
\tableheading{Configuration} & \tableheading{Active\\Workers} & \tableheading{Recall\\(\%)} & \tableheading{Containment\\(\%)} & \tableheading{Throughput\\(tokens/s)} & \tableheading{Shadow\\Memory\\(GiB)} \\
\midrule
\mbox{OD-MoE, BF16} & 8 & 100.00 & 100.00 & 3.95 & 76.01 \\
\mbox{OD-MoE, INT8} & 8 & 96.71 & 77.29 & 3.70 & 38.72 \\
\mbox{OD-MoE, NF4} & 8 & 91.98 & 51.30 & 3.41 & 25.48 \\
\addlinespace[2pt]
\mbox{MORE-MoE, \(G=8\)} & 8 & 95.82 & 69.72 & 7.45 & 23.49 \\
\mbox{MORE-MoE, \(G=10\)} & 10 & 99.24 & 94.82 & 7.63 & 23.49 \\
\bottomrule
\end{tabularx}
\end{table}

 All OD-MoE configurations use eight expert workers, while MORE-MoE is evaluated with both eight and ten workers. We evaluate OD-MoE under multiple shadow-model precision configurations. As shown in Table VII, reducing OD-MoE's shadow-model precision from BF16 to INT8 and NF4 substantially lowers GPU memory requirements but also reduces prediction quality and decode throughput. With the same eight-worker configuration, MORE-MoE achieves 7.45 tokens/s using a 23.49-GiB shadow model, compared with 3.95 tokens/s for OD-MoE with a 76.01-GiB BF16 shadow model. With two additional workers, MORE-MoE further improves prediction quality to 99.24\% average route-prediction recall and a 94.82\% top-8 containment rate, exceeding the prediction quality of INT8 OD-MoE while achieving nearly twice the decode throughput of BF16 OD-MoE.

\section{Heterogeneity-Aware Worker Coordination}\label{sec:10}

The experiments above assume a homogeneous pool of expert workers to isolate the core mechanisms of MORE-MoE. In practical edge and IoT deployments, however, participating devices may differ in hardware capability and runtime load. Some workers may be consistently slower due to weaker hardware, while others may experience temporary slowdowns due to competing workloads. Such performance heterogeneity directly affects distributed MoE inference: because a layer cannot complete until the outputs of all selected experts are received, a single slow worker can become a straggler and delay the entire layer.

\looseness=-1
This section examines how MORE-MoE coordinates its worker pool under persistent and transient performance heterogeneity. We introduce controlled variations in expert service times to emulate the effects of heterogeneous worker capabilities, network latency, and competing workloads. To characterize worker performance, MORE-MoE relies on measured expert service times, obtained through offline calibration for persistent heterogeneity and online monitoring for transient heterogeneity, without requiring knowledge of the underlying causes of slowdowns. Due to hardware availability, we retain the ten-worker testbed used in Section IV and emulate heterogeneity by injecting additional service latency into selected workers. This approach allows us to systematically vary the type and degree of heterogeneity in a controlled and repeatable manner while keeping the remaining system configuration unchanged.

We first evaluate persistent heterogeneity, in which performance differences among workers remain stable throughout inference. In each run, we randomly select two of the ten workers and impose an additional fixed service delay ranging from 0.5 to 6 ms across runs. MORE-MoE handles such persistent imbalance by profiling worker performance through a small number of calibration runs under identical workloads and deriving a fixed capability ranking. During execution, higher-probability candidate experts are preferentially assigned to faster workers, reducing the likelihood that consistently slower workers delay layer completion. We measure this effect using \emph{\textbf{layer-completion latency}}, defined as the time from issuing an MoE-layer request until all authoritative expert results have been received. Because a layer cannot proceed until every selected expert completes, this metric directly reflects the impact of worker imbalance. Results are averaged over the same benchmark used in the preceding experiments. As shown in Fig. 2(a), the benefit of capability-aware placement grows with the degree of heterogeneity: under a 6-ms injected delay, it reduces mean layer-completion latency from 6.93 ms with fixed placement to 2.06 ms, a reduction of 70.27\%.

\looseness=-1
With \(G = 10\) and \(k = 8\), the capability profiles described above are used to assign higher-probability candidate experts to the eight faster workers, while the two slowest workers preload surplus candidates under Candidate Widening. During inference, however, a normally fast worker may experience a temporary slowdown that the static capability ranking cannot capture. We emulate such transient heterogeneity by injecting an additional service delay ranging from 0.5 to 8 ms into one or two primary workers during two 16-token windows, with the delays applied across all 40 decoder layers. During execution, MORE-MoE continuously monitors expert service times and updates each worker's runtime status.

\begin{figure}[!t]
\centering
\includegraphics[width=\columnwidth,trim=14bp 5bp 3bp 8bp,clip]{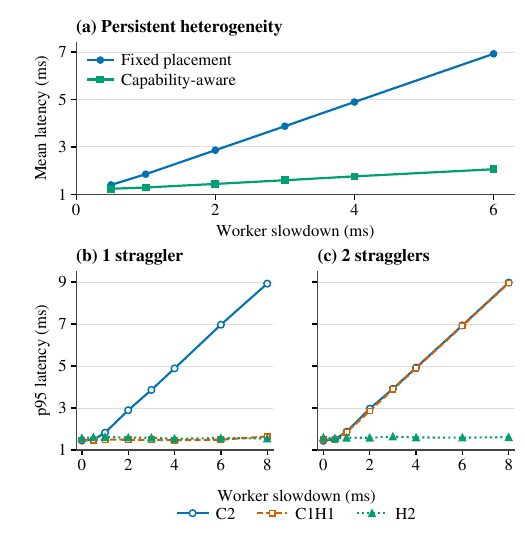}
\caption{Layer-completion latency with ten workers and \(k=8\): (a) mean latency under persistent heterogeneity; (b), (c) p95 latency under transient heterogeneity with one and two stragglers, respectively.}
\label{fig:2}
\end{figure}

\looseness=-1
When a transient straggler is detected, MORE-MoE can repurpose the surplus workers from candidate coverage to redundant execution: one or both surplus workers execute the affected authoritative experts in parallel with the straggling workers. MORE-MoE does not assume that a surplus worker will finish first; the main node simply accepts whichever valid result arrives first for each expert. This allows the system to trade candidate coverage for straggler mitigation without changing the authoritative routing decisions or model outputs. Table VIII summarizes the three allocation policies considered for a ten-worker pool with \(k = 8\): C2 uses both surplus workers for additional candidate coverage, C1H1 uses one for coverage and one for hedging, and H2 uses both for hedging.

\looseness=-1
Fig. 2(b) and 2(c) show that the best allocation of surplus workers depends on the number of transient stragglers. With one straggler, both C1H1 and H2 maintain nearly constant p95 layer-completion latency as the injected slowdown increases. C1H1 generally performs slightly better because one surplus worker is sufficient to hedge the straggler, leaving the other available to improve candidate coverage. With two stragglers, however, a single hedge is insufficient: C1H1 performs similarly to C2 because the unhedged straggler still dominates layer-completion latency. In contrast, H2 hedges both stragglers and maintains nearly constant latency as the slowdown increases.

\begin{table}[!t]
\caption{Surplus-Worker Allocation Policies Under Transient Heterogeneity (10 Workers, \(\mathbf{k = 8}\))}
\label{tab:8}
\centering
\footnotesize
\setlength{\tabcolsep}{2pt}
\renewcommand{\arraystretch}{1.18}
\setlength{\tableheaderheight}{2\baselineskip}
\begin{tabularx}{\columnwidth}{@{}>{\hsize=0.450000000\hsize\linewidth=\hsize\centering\arraybackslash}X>{\hsize=1.083333333\hsize\linewidth=\hsize\centering\arraybackslash}X>{\hsize=0.633333333\hsize\linewidth=\hsize\centering\arraybackslash}X>{\hsize=1.833333333\hsize\linewidth=\hsize\raggedright\arraybackslash}X@{}}
\toprule
\tableheading{Policy} & \tableheading{Candidate\\Width} & \tableheading{Hedging\\Workers} & \tableheading{Allocation} \\
\midrule
C2 & 10 & 0 & Both surplus workers widen candidate coverage \\
C1H1 & 9 & 1 & One worker widens coverage and one hedges a slow worker \\
H2 & 8 & 2 & Both surplus workers hedge slow workers \\
\bottomrule
\end{tabularx}
\end{table}

\looseness=-1
These results show that the surplus capacity introduced by Candidate Widening can serve more than one purpose. Under persistent heterogeneity, capability-aware placement assigns higher-probability candidate experts to faster workers, reducing the likelihood that consistently slower workers delay layer completion. Under transient heterogeneity, the same surplus workers can be reassigned from candidate coverage to redundant execution as runtime conditions change. While the mechanisms in Section III primarily reduce expert-loading and main--shadow synchronization overhead, heterogeneity-aware worker coordination further mitigates critical-path delays introduced by slow expert workers. Rather than reducing the intrinsic cost of individual expert operations, these mechanisms reduce the impact of worker performance variability on layer-completion latency. Our emulation captures differences in expert service times but not all aspects of hardware heterogeneity. For example, devices with lower CPU--GPU bandwidth would take longer to preload experts, potentially delaying expert availability. Evaluating these mechanisms on physically heterogeneous devices is left for future work.

\section{Discussion and Limitations}\label{sec:11}

\textbf{Applicability to other inference systems.} Although MORE-MoE is implemented using OD-MoE as the underlying framework, its mechanisms are not inherently restricted to OD-MoE. Role-Aware Hybrid Quantization is applicable to other predictive inference systems that employ auxiliary MoE models for expert prediction, where preserving routing behavior rather than model output quality is the primary objective. Candidate Widening is independent of the underlying expert-prediction mechanism and can potentially be adopted by other predictive expert-offloading approaches, such as FATE, YALIS, and AdapMoE, when additional preloading capacity is available. In single-device inference systems, for example, surplus candidates could be preloaded into available expert-cache space rather than onto additional workers. The alignment strategies are relevant to predictive systems that maintain and synchronize the autoregressive states of auxiliary and main models. Furthermore, capability-aware placement and redundant execution can be applied more broadly to collaborative MoE inference systems that support flexible expert assignment and have surplus worker capacity. While the underlying design principles are transferable, their effectiveness in other systems depends on the prediction mechanism, resource availability, and execution architecture. Evaluating these mechanisms in other inference frameworks remains future work.

\looseness=-1
\textbf{Applicability to other MoE models.} Although our evaluation focuses on Qwen3.6-35B-A3B, the design of MORE-MoE is not specific to this model. Role-Aware Hybrid Quantization exploits the structural distinction between routed experts and the non-expert backbone, which is common across MoE architectures. Its memory savings depend largely on the proportion of parameters occupied by routed experts. For Qwen3.6-35B-A3B, retaining the backbone in BF16 incurs only 0.77 GiB of additional GPU memory usage compared with Uniform Q4 (Table I), whereas this overhead may be greater for models with larger non-expert backbones. Candidate Widening is applicable to MoE models employing top-\(k\) routing, with its coverage gains depending on routing characteristics and candidate width. Its performance benefit may be greater for models with larger individual experts, where prediction misses can incur higher expert-loading costs. Among the alignment mechanisms, Asynchronous Alignment and Nonblocking Invalidation are not inherently restricted to a particular attention architecture, whereas Cyclic State Alignment specifically targets models with recurrent attention states. Asynchronous Alignment is expected to be particularly beneficial for hybrid linear-attention models employing direct state synchronization because of their larger state-transfer volumes. While these mechanisms are generally transferable, their configurations and relative performance benefits may vary across model architectures. Evaluating MORE-MoE on a broader range of MoE models remains future work.

\textbf{Batch size.} Our current implementation focuses on batch-size-one decoding, reflecting MORE-MoE's emphasis on interactive edge inference, where requests typically arrive as individual streams rather than the large concurrent workloads commonly encountered in datacenter serving. In such scenarios, minimizing single-stream inference latency and resource requirements takes precedence over maximizing aggregate throughput. Extending MORE-MoE to support multiple concurrent streams is nontrivial, as different tokens within a batch may activate different sets of experts. Consequently, the number of distinct experts required at each layer generally increases with batch size and may exceed the available number of workers, each of which currently maintains a single dynamic expert slot. Supporting larger batch sizes through multi-stream scheduling and batched expert execution is another direction for future work.

\looseness=-1
\textbf{Communication requirements.} The experiments in Section IV use a homogeneous wired testbed, with a direct 10-GbE link between the main and shadow nodes and 2.5-GbE connections for the expert workers. Section V introduces controlled variations in expert service times while retaining the same physical testbed. For edge deployments where a 10-GbE link is unavailable, the alignment experiments in Section III-D show that main--shadow synchronization traffic can be substantially reduced without severely degrading prediction quality. The per-step state-alignment payload is approximately 60 MiB under full alignment, 20 MiB under Cyclic-3, and 2 MiB under Cyclic-30. Omitting GDN alignment reduces this payload to tens of KiB, while token-only alignment requires transmitting essentially only the authoritative token. Meanwhile, the top-8 containment rate decreases from 76.96\% under full alignment to 74.27\% without GDN alignment and 73.61\% with token-only alignment (Table III, \(G = 8\)). Bandwidth-constrained deployments may therefore adopt longer alignment cycles or token-only alignment at a modest cost in prediction quality. Communication between the main node and expert workers differs in nature: each MoE layer requires the dispatch of its hidden representation and the return of authoritative expert outputs. Although these messages have relatively small payloads, their communication latency directly affects layer completion. Evaluating MORE-MoE under lower-bandwidth and higher-latency network conditions, including wireless networks, remains future work.

\looseness=-1
\textbf{Worker resource requirements and deployment.} Due to hardware availability, our testbed uses RTX 3090 GPUs for all expert workers, although each worker incurs only approximately 350 MiB of incremental GPU memory usage during inference. This modest footprint suggests the potential for deploying expert workers on resource-constrained edge platforms, such as iPhones and NVIDIA Jetson devices. Validating MORE-MoE on such platforms remains future work. Furthermore, our current implementation replicates the expert weight pool in each worker's host memory to support flexible expert assignment. On devices with limited system memory, expert weights could instead be stored on SSDs and prefetched into host memory based on the shadow model's predictions. Alternatively, experts could be partitioned across groups of workers, with expert placement and prediction-aware scheduling jointly optimized to reduce per-worker memory requirements while maintaining timely preloading. Exploring these alternatives is an important direction for future work.

\section{Conclusion}\label{sec:12}

This paper presents MORE-MoE, a collaborative MoE inference framework that reduces the GPU memory required for expert prediction while maintaining high prediction coverage and inference throughput. MORE-MoE uses Role-Aware Hybrid Quantization to compress the shadow model by aggressively quantizing routed experts while retaining higher precision for route-sensitive components. It further introduces Candidate Widening, which uses additional lightweight workers to preload more candidate experts and recover prediction coverage lost through quantization. Exploiting the observation that accurate expert prediction can be maintained with exact token alignment for committed steps but only loose state alignment, MORE-MoE reduces alignment overhead on the shadow's critical path through asynchronous and cyclic state alignment and Nonblocking Invalidation, maintaining timely predictions for hybrid linear-attention MoE models.

\looseness=-1
Our evaluation on Qwen3.6-35B-A3B shows that MORE-MoE fits its shadow model on a single 24-GiB consumer-grade GPU while achieving 99.24\% average route-prediction recall, a 94.82\% top-8 containment rate, and nearly 80\% of the decode throughput of a fully resident local BF16 deployment. Each expert worker incurs approximately 350 MiB of incremental GPU memory usage in our testbed, reducing the GPU memory barrier to collaborative BF16 MoE inference on resource-constrained edge devices. MORE-MoE also addresses worker heterogeneity through capability-aware placement and redundant execution using surplus workers. These results demonstrate that memory-efficient expert prediction, expanded candidate coverage, and efficient state alignment can be combined to achieve accurate and timely expert preloading under practical shadow-model GPU memory constraints, making predictive collaborative MoE inference more practical for resource-constrained edge environments.

\bibliographystyle{IEEEtran-layout}
\bibliography{references-style,references}
\end{document}